# Toward Autonomous Semiconductor Device Research: AI-Driven Measurement, Modeling, and Analysis

Liankai Zheng[1], Haowen Zhang[1], Gangping Yan[2], Zikang Mei[1], Yu Huang[1], Yaoxu Meng[1], Kai Jiang[1], Haoran Zhao[1], Zhiyu Lin[1], Xiuyan Li[1], Xueli Ma[2], Guilei Wang[2], Hao Meng[2], Xiaojun Guo[1,*] and Mengwei Si[1,*]

[1] National Key Laboratory of Advanced Micro and Nano Manufacture Technology and School of Information Science and Electronic Engineering, Shanghai Jiao Tong University, Shanghai, China

[2] Beijing Superstring Academy of Memory Technology, Beijing, China

[*] Email: x.guo@sjtu.edu.cn, mengwei.si@sjtu.edu.cn

Equally Contributing: Liankai Zheng, Haowen Zhang

# Abstract

Rapid advances in large language models (LLMs) and AI agents offer new opportunities to accelerate semiconductor research by linking experiments directly to modeling and analysis. In this work, we present Semiconductor agent Harness for Automated Research and Physics (SHARP), an LLM-based agent harness that integrates multi-agent collaboration, expert-defined protocols, and programmable instruments to automate semiconductor device characterization and analysis. Three cases on oxide semiconductor transistors demonstrate its capabilities. First, SHARP measured the current-voltage and capacitance-voltage characteristics of an oxide semiconductor transistor and used the data to construct a SPICE-compatible compact model. Second, it autonomously selected complementary electrical measurements to extract and analyze dielectric defect distributions and channel defect distributions in oxide semiconductor transistors. Third, it characterized and modeled positive bias temperature instability to evaluate the degradation mechanisms. In all three studies, SHARP substantially shortened the time required for the tasks compared with conventional expert-driven workflows. These results demonstrate the potential of LLM-based agent harness to accelerate semiconductor device research, from electrical measurement to circuit model development and physical mechanisms.

# Introduction

Building on the transformer architecture and subsequent advances in large-scale pretraining, large language models (LLMs) have gained widespread use and are increasingly being applied to scientific research [1-9]. When coupled to software and laboratory instruments, LLM-based agents can search the literature, design experiments, and use measured results to guide subsequent tests. Demonstrations in chemistry, materials and biomedical sciences have shown how agents can connect these processes [10-21].

Semiconductor device characterization involves many such processes (**Fig. 1a**), but it still requires specialized expertise and takes time. First, the large number of measurement, modeling and analysis methods reported in the literature makes it difficult to identify those best suited to a particular device. Second, selecting a test and specifying parameters in specific measurement (such as bias range, frequency, timing and so on) requires expertise in both device physics and instrumentation. Third, executing complex measurement sequences, fitting device models, and analyzing the results demand considerable researcher effort.

AI has the potential to play a major role in semiconductor device characterization for three reasons. a) AI agent can automatically search the literature and extract the measurement procedures, operating conditions, and modeling approaches relevant to a given device. b) Through existing instrument-control interfaces, AI agent can configure laboratory instruments, execute the selected test sequence, and acquire electrical data. c) AI agent can fit device models to the measurements and extract parameters whose dependence on bias or temperature helps identify physical mechanisms consistent with the observed behavior. Therefore, a well-designed multi-agent system for semiconductor research will deliver substantial efficiency gains in semiconductor research (**Fig. 1b**).

We evaluate such a system on oxide semiconductor transistors. Oxide semiconductors are promising channel materials [22-26], which are attractive for back-end-of-line integration and dynamic random-access memory (DRAM) [27-36]. Three challenges make oxide semiconductor transistors a useful test case. First, numerous compact models have been reported for oxide semiconductor transistors, including physics-based compact models [37-42] and machine-learning-based models [43-46]. However, selecting an appropriate model and fitting its parameters to measurements take time. Second, the literature describes a wide range of methods for extracting defect densities in oxide semiconductor transistors, including electrical methods [47-52] and light-based methods [53-58]. Choosing and performing a method suited to the device and the defect position requires specialized expertise. Third, the research on positive bias temperature instability (PBTI) is similarly complex [59-65]. Multiple mechanisms can contribute to the threshold-voltage ($V_{th}$) shift ($\Delta V_{th}$), making it difficult to distinguish their individual contributions [66–78].

In this work, we propose and develop an LLM-based agent harness that integrates multi-agent collaboration, expert-defined protocols, and programmable instruments to automate semiconductor device characterization and analysis, named Semiconductor agent Harness for Automated Research and Physics (SHARP). Three distinct capabilities are demonstrated. First, SHARP automates the measurement of transistor characteristics and converts the measured data into a SPICE-compatible compact model with high accuracy and a low parameter count. Second, SHARP extracts the dielectric and channel defect distributions of oxide-semiconductor transistors—a considerably more demanding task. For this task, SHARP independently reviews the literature, plans and completes the measurements, and finally extracts the defect distributions of both the dielectric and the channel and proposes possible mechanisms. Third, SHARP carries out a PBTI study that integrates literature review, planning, measurement, modeling, and analysis. By combining automated PBTI measurement with joint modeling across oxide-semiconductor transistors from different fabrication processes, it elucidates the PBTI degradation mechanisms. Across these three representative tasks in semiconductor device research, SHARP operated far more efficiently than human researchers, underscoring the potential of the SHARP system for semiconductor device research.

# The SHARP System

The SHARP system is developed to realize autonomous semiconductor research through literature review, measurement planning, measurement performing, modeling and analysis (**Fig. 1c**). The researcher specifies the research goals and experimental constraints in natural language. An LLM coordinates the work, drawing on an expert skills library (ESL) for experimental guidance and invoking Python tools through the Model Context Protocol (MCP). Instrument-control tools send commands and acquire data through USB interfaces. A switching matrix connects the device at the probe station to source/measure units (SMU) for DC characterization, waveform generator/fast measurement units (WGFMU) for pulsed measurements, and an LCR meter or other AC instruments for frequency-dependent measurements. A temperature controller supports experiments under different temperatures.

The SHARP system is based on the multi-agent collaboration architecture, including literature agent, planning agent, measurement agent, modeling agent and analysis agent. A main agent gets the goals from the human scientist and assigns work to five specialized agents according to the research goals (**Fig. 1d**). The literature agent identifies relevant measurement methods, physical models and mechanisms from published studies. The planning agent translates the selected method into an experimental sequence, specifying instrument settings, bias conditions, and timing. The measurement agent is the only agent authorized to control the laboratory instruments. While receiving a task from the planning agent, it checks the instrument status and invokes the instrument-control MCP tools to execute the planned measurement protocol. Throughout the test, it monitors the state of the device-under-test (DUT) and continuously checks the reliability of the acquired data. The modeling agent fits candidate models to the data and evaluates their agreement with the measurements, while the analysis agent examines which physical mechanisms are consistent with the observed physical phenomenon. The main agent monitors the entire research workflow, coordinates the specialized agents, and reviews the results to determine whether to repeat the workflow. If the results meet the researcher’s requirements, the main agent delivers the final outputs, including the report, raw data, plots, and modeling results.

The ESL plays a critical role throughout the research workflow by defining the rules each agent follows and ensuring that the workflow proceeds as intended (**Fig. 1e**). During experiment design, the planning agent uses device-specific knowledge of charge transport, reliability mechanisms, and voltage and current limits to select pre-tests, sampling intervals, and stress and readout conditions. During specific measurement, the measurement agent consults the ESL to configure instrument connections, measurement ranges, settling times and so on. The ESL also specifies what to monitor, when to interrupt a test, and how to check whether a corrective action has restored reliable operation. The ESL draws on findings from literature reviews and knowledge contributed by human experts. Also, after each research workflow, the AI summarizes the expert knowledge from this workflow, and human experts review the knowledge before approved entries are added to the ESL. Two specific examples to present the importance of ESL are shown in **Supplementary Fig. 2.**

The MCP tools provide the executable procedures used to carry out these protocols (**Fig. 1f**). During tool development, AI-written Python scripts are bench-tested by researchers, who check that the instrument carries on the intended sequence and returns the expected measurement output. Bench-test feedback guides revisions before the validated scripts are packaged and registered as reusable MCP tools. This allows the measurement agent to apply a tested procedure under the bias and timing conditions selected for a particular device, while the modeling and analysis agents use the resulting data to address the researcher’s original requirement.

# Results

We first used SHARP to construct a compact model of an indium oxide ($InO_x$) transistor for SPICE circuit simulation, based on the Kolmogorov-Arnold network (KAN) method [79][80]. The transistors were fabricated according to the authors’ previous work [25][30]. The details about the KAN modeling method are shown in **Supplementary Fig. 3.** Starting from a researcher’s request for a circuit-ready model, the main agent assigned data acquisition to the measurement agent and model construction to the modeling agent (**Fig. 2a**). The measurement agent checked the instrument status and configured the switching matrix to connect the device to a semiconductor parameter analyzer for current-voltage (I-V) measurements and an LCR meter for capacitance-voltage (C-V) measurements. It then acquired the drain current-gate voltage ($I_D$-$V_G$), drain current-drain voltage ($I_D$-$V_D$), and C-V characteristics, which are usually used in device modeling. A schematic and a transmission electron microscopy (TEM) image of an $InO_x$ device with a top-gated structure are presented in **Fig. 2b**.

The modeling agent coordinated four sub-subagents to fit the physics-based core, train a KAN, prune the network, and convert the retained functions into symbolic expressions (**Fig. 2a**), as has been developed like in ref. [80]. The first sub-subagent fitted the core model to the measured I-V and C-V data to establish the baseline device parameters. The KAN then learned how the corrections to this baseline varied with $V_G$ and $V_D$. Specifically, it applied multiplicative corrections to field-effect mobility ($\mu_{FE}$) and parasitic capacitance ($C_P$), and additive corrections to gate capacitance ($C_G$), $V_{th}$, and $I_D$ (**Fig. 2c**). After pruning weak connections, the final sub-subagent approximated each retained B-spline function with one or two symbolic terms and incorporated these expressions into a Verilog-A compact model for SPICE simulation.

For a top-gated $InO_x$ transistor, the model reproduced both subthreshold and on-state $I_D$ at four $V_D$ from 0.05 to 1 V (**Fig. 2d,e**). It also realized well-modeling on the $I_D$-$V_D$ (**Fig. 2f**) and the C-V characteristics at 1, 10, and 100 kHz (**Fig. 2g**). Relative to the respective baseline errors, each normalized to 1, automated modeling reduced the root-mean-square error (RMSE) to 0.065 for I-V and 0.163 for C-V curves. The model parameter count fell from 10,148 to 1,510, an 85% reduction (**Fig. 2h**). The SHARP workflow completed the modeling task in 2.5 h, compared with 8 h for the manual workflow (**Fig. 2i**). Human-expert task times were estimated based on industrial semiconductor development practices, while SHARP execution times were directly recorded by the system.

We next used SHARP to investigate how a niobium oxide ($NbO_x$) interlayer affects dielectric defects in $InO_x$ transistors and how plasma treatment affects channel defects in indium gallium zinc oxide (IGZO) transistors. Under the coordination of the main agent, the literature agent identified two methods suited to the respective defect populations. It selected AC transconductance (AC-$G_m$) measurements for dielectric defects, as has been developed like in ref. [81-84], and single-pulse charge pumping (SPCP) for channel defects (both semiconductor to dielectric interface and semiconductor bulk), as has been developed like in ref. [85-88]. The planning agent translated these methods into specific measurement protocols and instrument settings, such as range of $V_G$/$V_D$, frequencies, range of transimpedance amplifier (TIA), sensitivity range of lock-in amplifier and so on for AC-$G_m$ measurement. For SPCP measurements, the planning agent specified the high level of the gate pulse, the sweep range and step size for the low level, the pulse width, and the rise and fall times, etc. After planning, the measurement agent configured the instruments and acquired the electrical responses, which the analysis agent used to extract the defect distributions (**Fig. 3a**).

For the dielectric defect distribution extraction (AC-$G_m$ method), the measurement agent superimposed a small AC signal on the DC $V_G$ and recorded the AC source current ($I_S$) with a lock-in amplifier (**Fig. 3b**). It measured the transconductance from 10 Hz to 100 kHz for two $InO_x$ gate stacks, one with hafnium oxide ($HfO_x$) directly on the channel and the other with an $NbO_x$ interlayer between $HfO_x$ and $InO_x$. The stack with the interlayer exhibited weaker frequency dispersion over the $V_G$ sweep (**Fig. 3c**). Using the dependence of transconductance on gate bias and frequency [82], the analysis agent mapped dielectric defect density as a function of defect energy and distance from the channel interface (**Fig. 3d**). The details about AC-$G_m$ method are shown in **Supplementary Fig. 4**. The extracted distributions showed that the $NbO_x$ interlayer reduced the density of shallow defects within the region probed by AC-$G_m$ (**Fig. 3h**).

For the channel defect distribution extraction, the measurement agent varied the low level of the gate pulse and recorded the source-drain current ($I_{SD}$) during trapping and detrapping (**Fig. 3e,f**). The analysis agent integrated the difference between the rising- and falling-edge current transients to obtain the trapped charge, then used its energy dependence to extract the channel defect density. The details about SPCP method are shown in **Supplementary Fig. 5**. The plasma-treated device exhibited a larger trapping-current peak and a higher defect density near the conduction-band edge, reaching approximately $1.2 \times 10^{13}$ $cm^{-2}$ $eV^{-1}$ compared with $5.6 \times 10^{12}$ $cm^{-2}$ $eV^{-1}$ in the untreated device (**Fig. 3g**). To investigate the physical origin of the increased defect density, the analysis agent compared the energy distributions of defects extracted from the untreated and plasma-treated IGZO transistors. It then correlated the observed increase in shallow defects near the conduction-band edge with previously reported mechanisms of plasma-induced damage in IGZO [89][90]. Based on this comparison, the analysis agent proposed that plasma treatment could disrupt metal–oxygen bonds and promote the formation of oxygen vacancies, potentially introducing additional defects in the IGZO channel (Fig. 3i). Across the two studies, the estimated time for literature review, experiment planning, and data analysis decreased from 51 h for the manual workflow to 1.6 h with SHARP, a 97% reduction (**Fig. 3j**).

Next, we employed SHARP to investigate how the gate dielectric influences the magnitude and sign of the $\Delta V_{th}$ during PBTI testing. We compared three $InO_x$ transistor structures in which $HfO_x$ either contacted the channel directly or was separated from it by an aluminum oxide ($AlO_x$) or $NbO_x$ interlayer. The basic $I_D$-$V_G$ characteristics of these three transistors are shown in **Supplementary Fig. 6**. The literature agent identified the measure-stress-measure (MSM) method and candidate models for the time dependence of $\Delta V_{th}$. The planning agent specified the stress and readout waveforms, and the measurement agent operated the WGFMU and temperature controller to acquire data from 10 µs to 1,500 s at room temperature, 80 °C, and 120 °C (**Fig. 4a**).

The three gate stacks exhibited distinct responses to positive bias stress. At room temperature, $\Delta V_{th}$ in the $AlO_x$-interlayer device rose to a maximum and remained positive at 1,500 s, while the devices with $HfO_x$ alone and with an $NbO_x$ interlayer both exhibited negative shifts by the end of the test. At 120 °C, all three devices exhibited negative shifts at 1,500 s (**Fig. 4b-d**). To assess whether the models could predict this late-time behavior, the modeling agent fitted the first 1,000 s of data and reserved the remaining 500 s for validation. Among the candidate models, a positive stretched-exponential (SE) term combined with a negative power-law (PL) term yielded the lowest RMSE for each gate stack (**Fig. 4e**). Joint fitting across three devices (the details are shown in **Supplementary Fig. 7**) revealed how the two terms could account for the difference in sign across devices (**Fig. 4f**). After 1,000 s at room temperature, the fitted positive contribution was +153 mV for $HfO_x$ alone, +416 mV with the $AlO_x$ interlayer, and +46 mV with the $NbO_x$ interlayer. The negative contribution, shared across the three stacks in the model, was −255 mV. The analysis agent proposed electron trapping in the gate dielectric as a possible origin of the stack-dependent positive contribution (**Fig. 4g**) [60]. For the negative contribution, the analysis agent proposed that hydrogen migration and donor activation could increase the electron density in the common $InO_x$ channel and shift the $V_{th}$ downward (Fig. 4h) [66][74]. Literature review, planning, modeling, and analysis took 0.8 h with SHARP, compared with 48 h for the manual workflow, a 98% reduction (**Fig. 4i**).

# Discussion

In this work, SHARP system was proposed and developed, combining a main agent and five specialized agents with the ESL and MCP tools. Three studies on oxide semiconductor transistors demonstrate its application to representative tasks in device research and development. For compact modeling, SHARP produced a SPICE-compatible model that reproduced both the current and capacitance characteristics of an $InO_x$ transistor. For defect characterization, it selected complementary electrical measurements to map dielectric traps in $InO_x$ transistors and channel traps in IGZO transistors. For reliability assessment, SHARP measured $\Delta V_{th}$ under PBTI stress and jointly modeled the responses of three gate stacks to evaluate candidate degradation mechanisms. Across these studies, SHARP substantially reduced the time required for the tasks compared with conventional expert-driven workflows, with the largest gains in the defect and reliability studies, where literature review, experimental planning, and data interpretation were closely linked. Extending SHARP to other device technologies could accelerate systematic comparisons of materials, fabrication processes, and reliability mechanisms across semiconductor research.

# Methods

## Electrical Measurement Instrument Used in the SHARP System

Electrical measurements were performed on a probe station (Cindbest CGO-4). A Keysight B2201A switching matrix connected the device terminals to the instruments required for each measurement. The SMU of a Keysight B1500A semiconductor parameter analyzer recorded the DC transfer and output characteristics. Its WGFMU generated voltage pulses and acquired transient currents for SPCP and MSM experiments. A Keysight E4980A LCR meter measured C-V characteristics at multiple frequencies. For AC-$G_m$ measurements, two SDG2042X arbitrary waveform generators supplied the gate and drain signals, respectively. An SR570 low-noise current preamplifier converted the AC source current into a voltage signal, which an OE1022 lock-in amplifier detected at the excitation frequency. The temperature-control setup included a heating unit (HT-400).

## Multi-agent System Platform Development

The SHARP system was implemented in DeepSeek Harness, including the ESL, the software for planning and coordinating tasks across agents, and all MCP tools for instrument control, data analysis, and device modeling. The main agent assigns tasks to specialized agents and monitors their progress. Only the measurement agent is authorized to operate laboratory instruments. The complete source code is publicly available on GitHub:

https://github.com/LiankaiZheng/DSH_Aaauto_Research

## MCP and ESL Development

The MCP tools were developed through AI-assisted Python scripting and bench validation. An LLM generated Python scripts for instrument configuration, test sequencing, data acquisition, and result storage. Researchers tested each script on the target measurement setup, examined the acquired waveforms for incomplete settling and parasitic effects, and revised and retested the script as needed. The validated routines were then packaged and registered as named tools on an MCP server to DeepSeek Harness. At runtime, the measurement agent used the MCP client to discover the available tools and translate the requested test conditions into structured inputs. This interface allowed the agent to configure sweep parameters, preview and execute the validated test sequence, monitor execution status, and retrieve the measurement data.

The ESL was implemented in DeepSeek Harness as a collection of reusable skill files that SHARP agents could invoke during a research workflow. The files encoded experimental protocols and decision rules drawn from published methods and contributions from device experts. During planning, the relevant skills guided the selection of voltage and current limits, pre-tests, and stress and readout conditions. During measurement, they specified instrument settings, settling times, and criteria for stopping or repeating a test based on leakage, probe contact, noise, or repeatability. Analysis skills covered parameter extraction, uncertainty assessment, and reporting. After each workflow, the system summarized lessons from the run and proposed updates to the skill files. Human experts reviewed these updates before approved procedures were incorporated into the library for use with new devices, instruments, and test protocols.

## Supporting Information

Additional details are shown in Supplementary.

## Author Contributions

L.K.Z. conceived the idea for the SHARP system. M.W.S. supervised the whole program. L.K.Z. and H.W.Z. finished the agent development. G.P.Y., X.L.M., G.L.W., and H.M. evaluated the scientist time cost according to industrial semiconductor development practice. L.K.Z., Y.X.M., Y.H., Z.K.M. and X.J.G. performed the KAN modeling agent development. L.K.Z. and H.W.Z. carry on the measurement system bench testing. L.K.Z., K.J. and H.R.Z. finished the device fabrication. Z.Y.L. provided the advice on PBTI measurements. X.Y.L. provided the advice on the AI agent development. L.K.Z., H.W.Z. and M.W.S. wrote the manuscript and all the co-authors reviewed it.

## Acknowledgment

This work was supported by the National Natural Science Foundation of China (Nos. 62274107 and 92264204).

# Introduction to the SHARP System

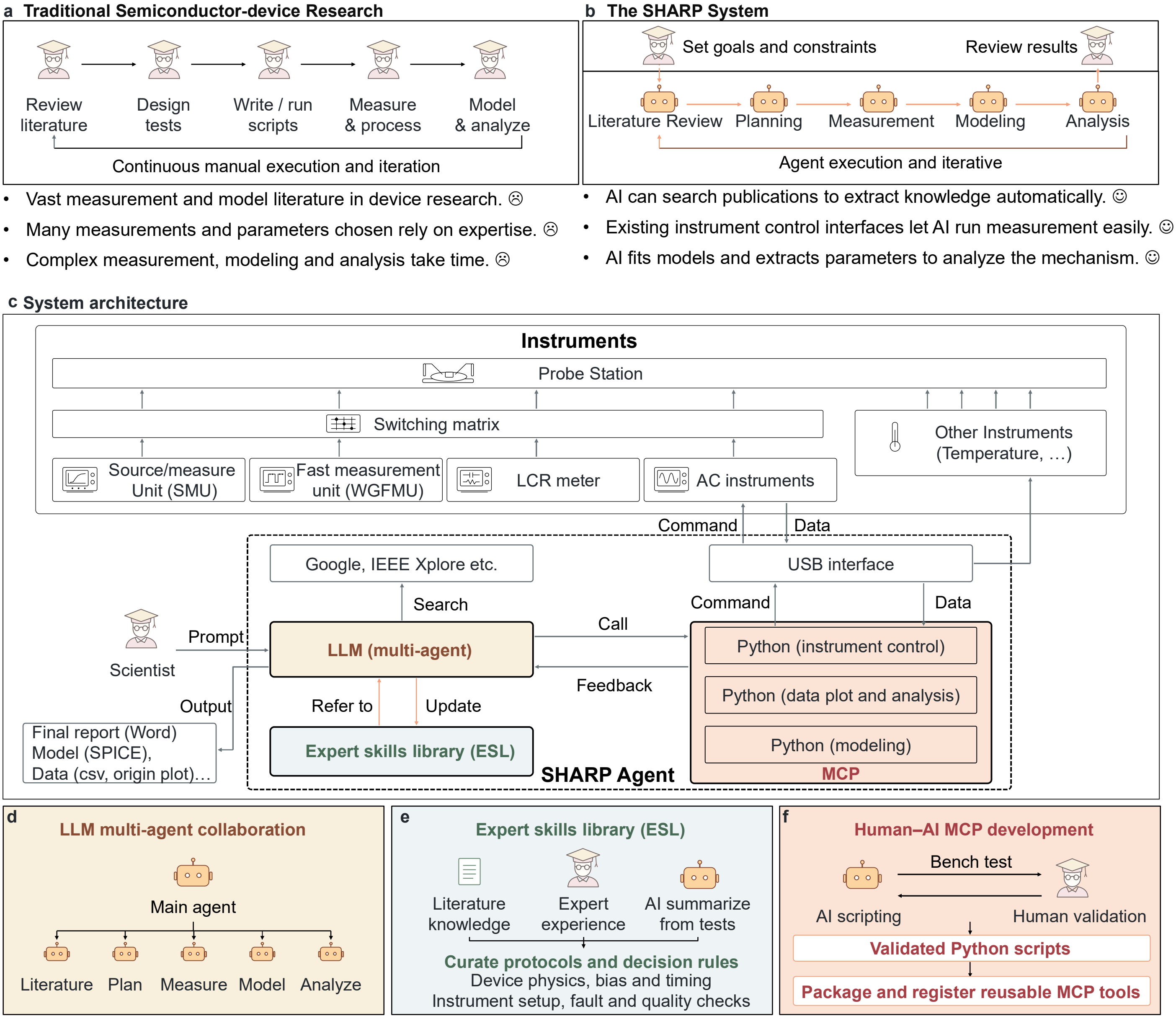

**Fig. 1 | Overview of the SHARP System**. **a** Conventional workflow in which researchers review the literature, design tests, write and run scripts, process measurements, and fit and interpret device models. **b** In SHARP system, researchers set goals and constraints and review the results, while AI agents iteratively plan, execute, and analyze experiments. **c** System architecture linking a large language model (LLM), an expert skills library (ESL), and Python tools accessed through the Model Context Protocol (MCP). These tools connect the agents to laboratory instruments and support data analysis and device modeling. **d** A main agent coordinates five specialized agents for literature review, planning, measurement, modeling, and analysis. **e** The ESL integrates published knowledge, expert

experience, and findings from prior tests into experimental protocols and decision rules. **f** Researchers validate AI-generated Python scripts through bench testing before the scripts are packaged and registered as reusable MCP tools.

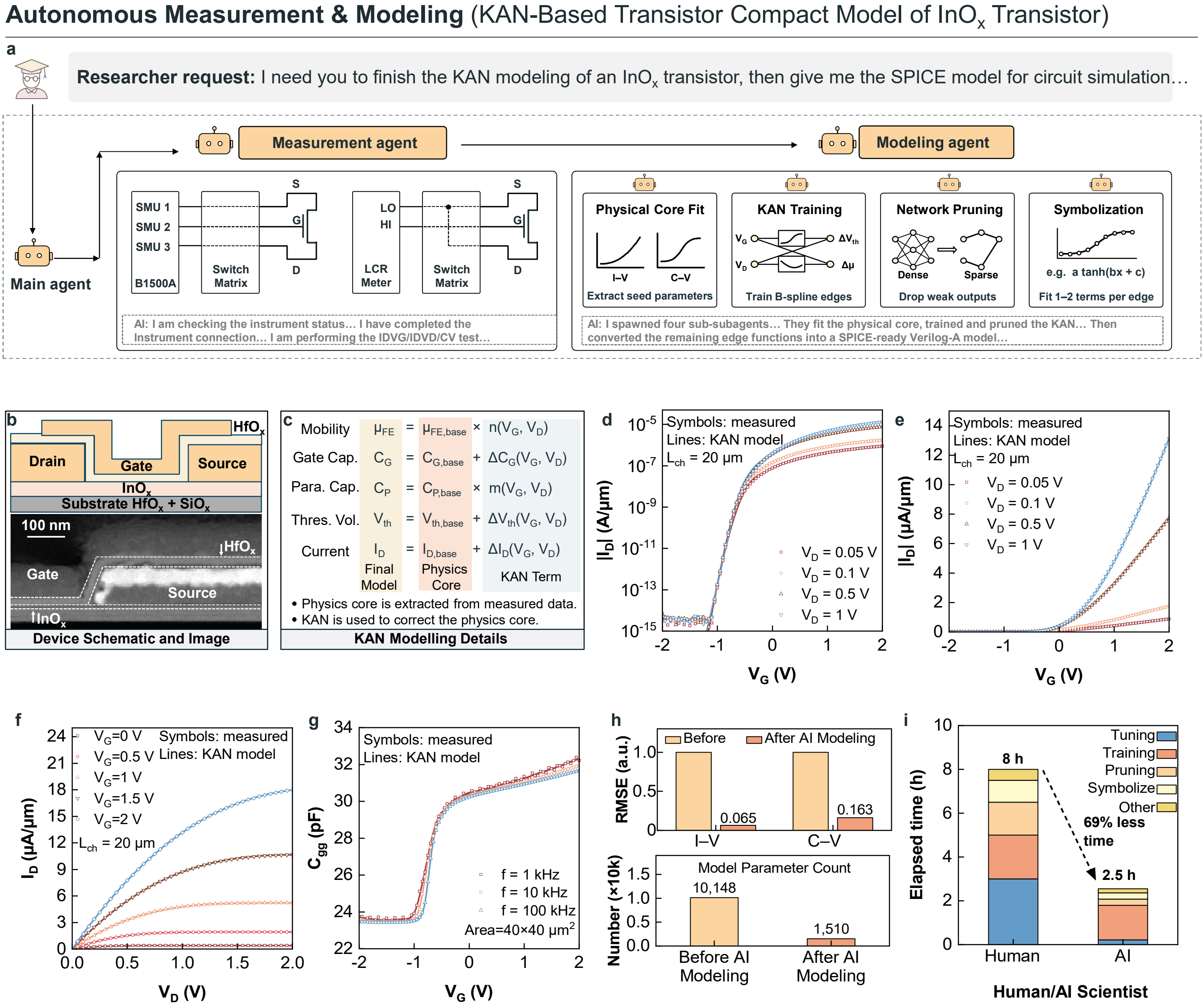

**Fig. 2 | Automated measurement and compact modeling of an $InO_x$ transistor using a Kolmogorov-Arnold network (KAN).** **a** The measurement agent acquires current-voltage (I-V) and capacitance-voltage (C-V) data. The modeling agent spawns 4 sub-subagents to fit a physics-based model to the measurements, train and prune a KAN, and convert the retained network functions into symbolic expressions for a Verilog-A model for SPICE simulation. **b** Device schematic and transmission electron microscopy (TEM) image of the $InO_x$ transistor. Scale bar, 100 nm. **c** The KAN learns gate-voltage ($V_G$) and drain-voltage ($V_D$)-dependent corrections to the mobility, gate and parasitic capacitances, threshold voltage, and drain current of the physics-core. **d-f** Measured and modeled $I_D$-$V_G$ characteristics on logarithmic (d) and linear (e) current scales, and $I_D$-$V_D$ characteristics (f). **g** Measured and modeled C-V characteristic at different frequencies. **h** Automated modeling reduces the normalized root-mean-square error

(RMSE) from 1 to 0.065 for I-V and to 0.163 for C-V, while reducing the parameter count from 10,148 to 1,510. **i** Comparison of required modeling time between human and AI.

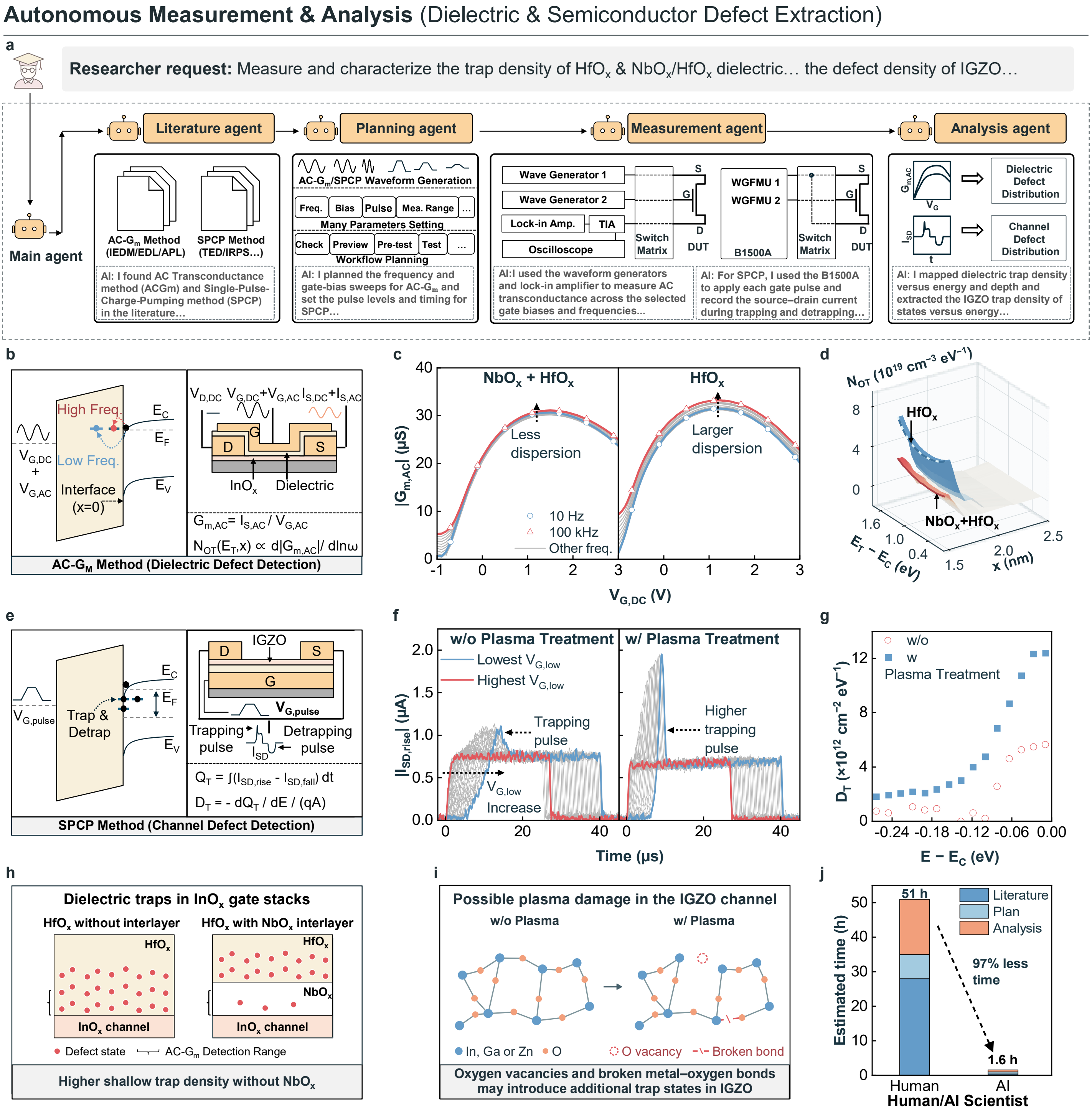

**Fig. 3 | Autonomous measurement and extraction of dielectric and channel trap densities in oxide transistors.** **a** The main agent coordinates literature review, experiment planning, measurement, and analysis to extract trap distributions in the gate dielectrics of $InO_x$ transistors and in indium gallium zinc oxide (IGZO) channels. **b** Principle and measurement configuration of the AC transconductance (AC-$G_m$) method for probing dielectric traps. **c**

Measured AC transconductance as a function of $V_G$ from 10 Hz to 100 kHz, showing weaker frequency dispersion in the $HfO_x$ gate stack with an $NbO_x$ interlayer. **d** Extracted dielectric trap density as a function of trap energy and distance from the channel interface. **e** Principle of single-pulse charge pumping (SPCP) for extracting the channel trap density from transient source-drain currents during trapping and detrapping. A and q are the area of gate capacitor and the elementary charge, respectively. **f** Measured current transients at different gate-pulse low levels for IGZO channels with and without plasma treatment. **g** The plasma-treated channel exhibits a higher trap density near the conduction-band edge. **h** Schematic of the $InO_x$ gate stacks showing a lower shallow-trap density within the AC-$G_m$ detection range when the $NbO_x$ interlayer is stacked between $InO_x$ channel and $HfO_x$. **i** Possible origin of the additional IGZO channel traps after plasma treatment, including oxygen vacancies and broken metal-oxygen bonds, which is proposed by the analysis agent. **j** Required time for literature review, planning, and analysis decreases from 51 h for the manual workflow to 1.6 h for the AI workflow, a 97% reduction.

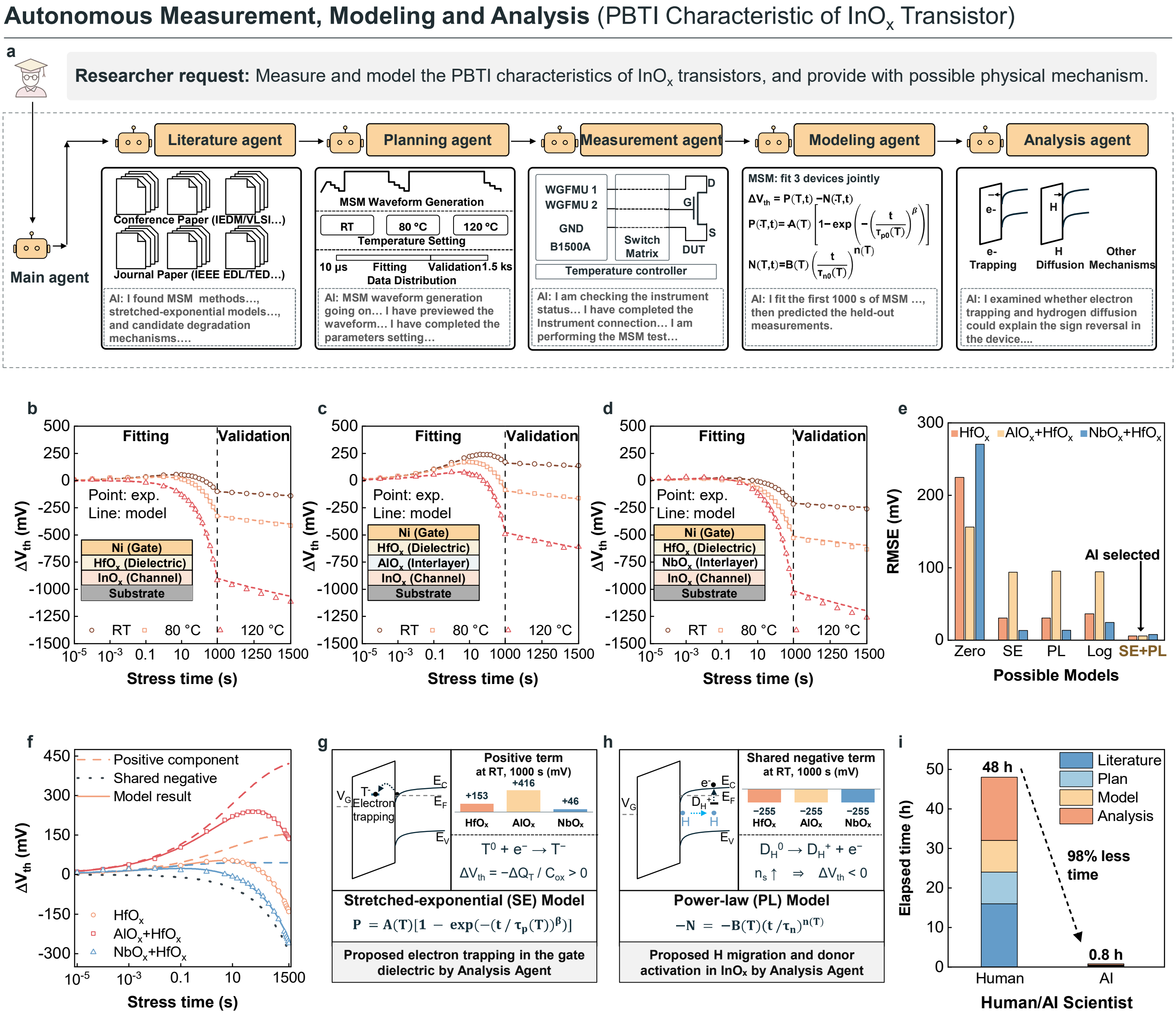

**Fig. 4 | Autonomous measurement, modeling, and analysis of positive bias temperature instability (PBTI) in $InO_x$ transistors.** **a** The main agent coordinates literature review, planning and execution of measure-stress-measure (MSM) experiments, joint fitting of data from three gate stacks, and analysis of candidate degradation mechanisms. **b-d** Measured and modeled threshold-voltage shifts ($\Delta V_{th}$) as a function of stress time at room temperature, 80 °C, and 120 °C for transistors with $HfO_x$ alone (b), an $AlO_x$ interlayer (c), or an $NbO_x$ interlayer (d). The first 1,000 s of data are used for fitting, and the remaining data up to 1,500 s are used for validation. **e** The modeling agent selects the combined stretched-exponential and power-law (SE + PL) model, which yields the lowest root-mean-square error for all three gate stacks. **f** Decomposition of the room-temperature $\Delta V_{th}$ into a gate-stack-dependent positive component and a shared negative component. **g** The analysis agent proposes electron trapping in the gate dielectric

as the origin of the positive SE component, which is largest for the $AlO_x$ interlayer. **h** Hydrogen migration and donor activation in the $InO_x$ channel are proposed as the origin of the negative PL component, which reaches −255 mV after 1,000 s at room temperature for all three stacks. **i** Elapsed time for literature review, planning, modeling, and analysis decreases from 48 h for the manual workflow to 0.8 h for the AI workflow, a 98% reduction.

**Supplementary**

# Toward Autonomous Semiconductor Device Research: AI-Driven Measurement, Modeling, and Analysis

Liankai Zheng[1], Haowen Zhang[1], Gangping Yan[2], Zikang Mei[1], Yu Huang[1], Yaoxu Meng[1], Kai Jiang[1], Haoran Zhao[1], Zhiyu Lin[1], Xiuyan Li[1], Xueli Ma[2], Guilei Wang[2], Hao Meng[2], Xiaojun Guo[1,*] and Mengwei Si[1,*]

[1] National Key Laboratory of Advanced Micro and Nano Manufacture Technology and School of Information Science and Electronic Engineering, Shanghai Jiao Tong University, Shanghai, China

[2] Beijing Superstring Academy of Memory Technology, Beijing, China

[*] Email: x.guo@sjtu.edu.cn, mengwei.si@sjtu.edu.cn

Equally Contributing: Liankai Zheng, Haowen Zhang

# 1. The SHARP System

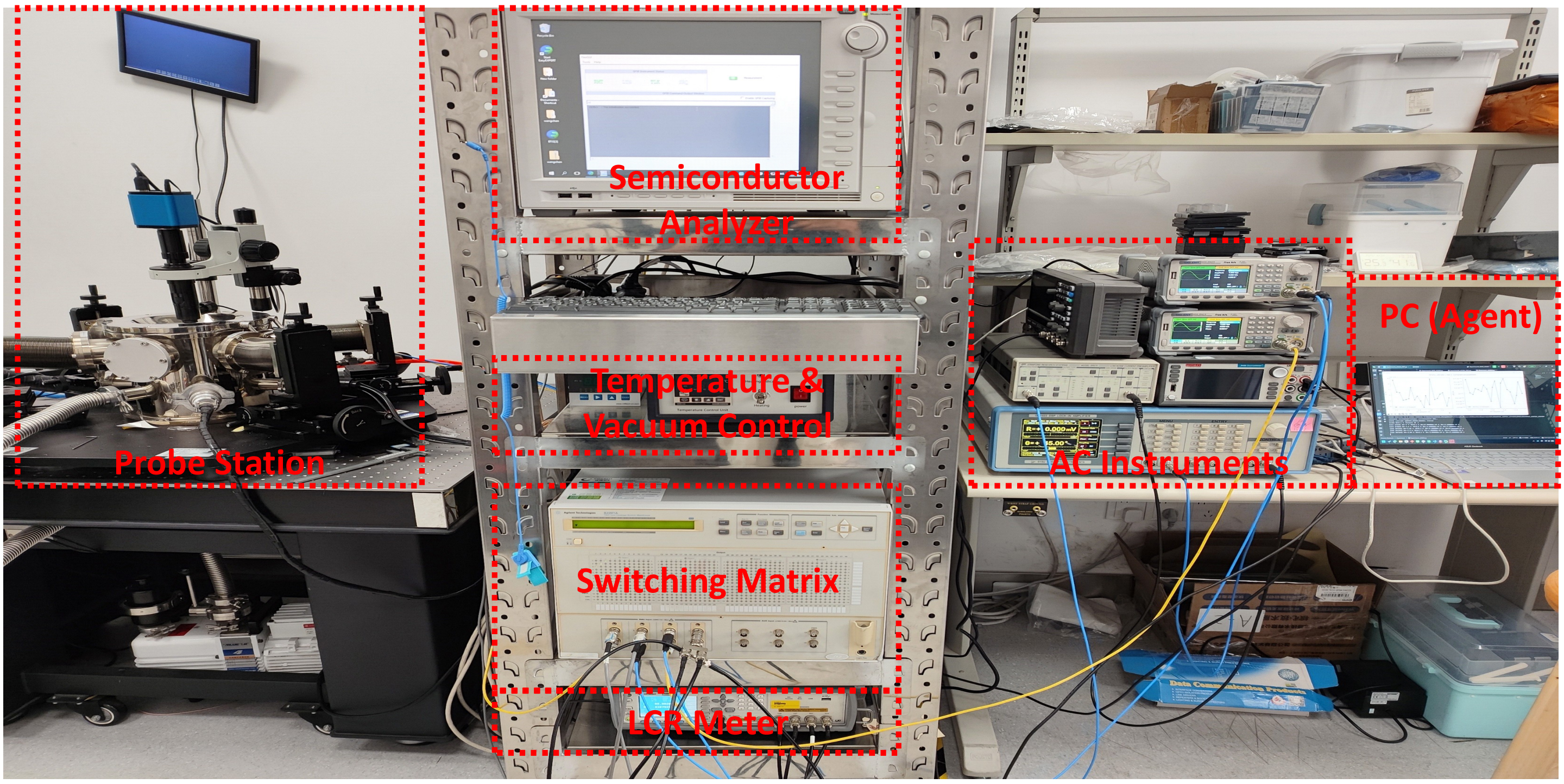

**Supplementary Fig. 1 |** Photo of the SHARP system.

# 2. Details and Examples of Expert Skills Library (ESL)

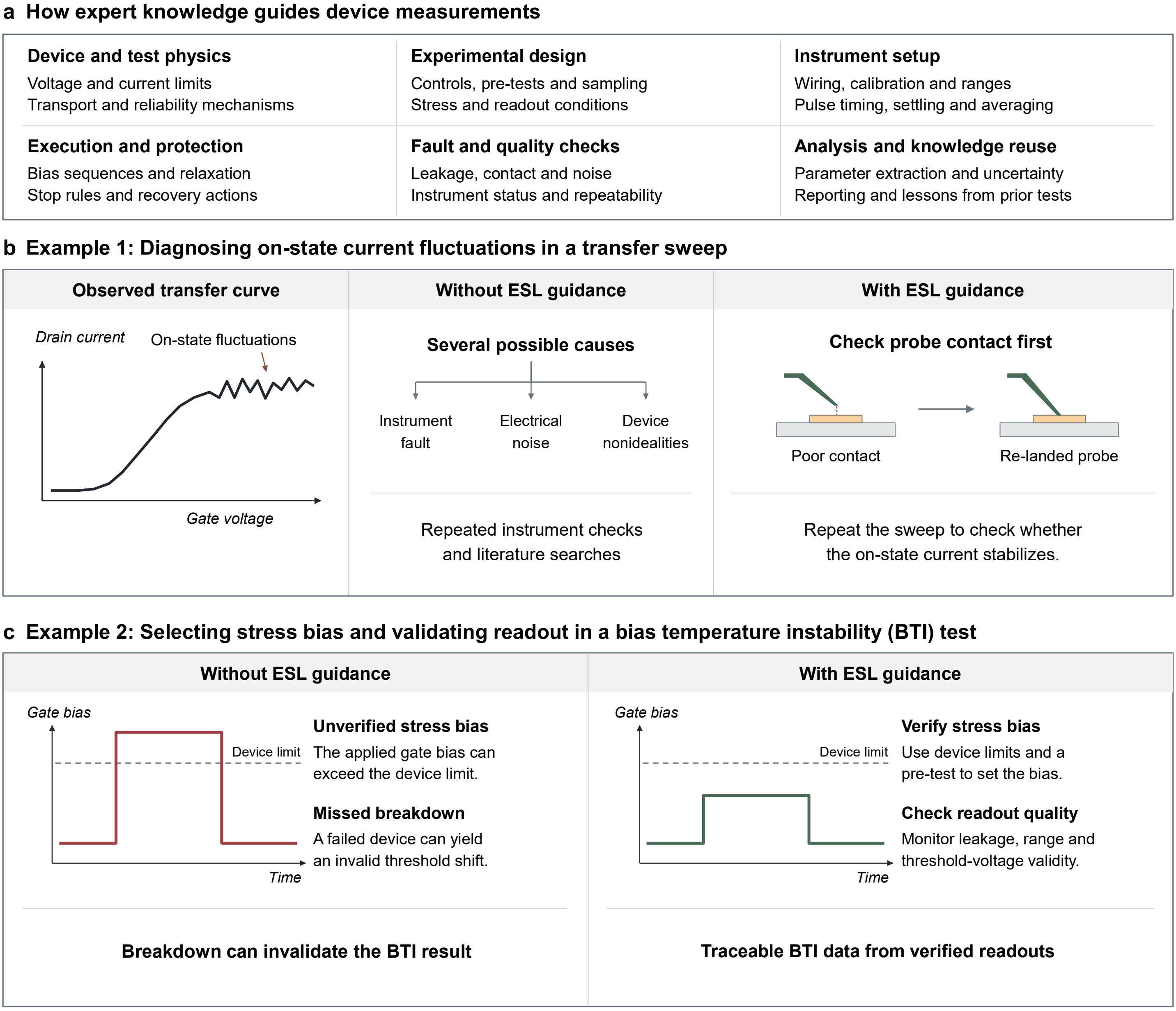

**Supplementary Fig. 2 |** Role of the ESL in transistor measurements. a The ESL guides experimental design, instrument setup, device protection, data quality checks, and analysis. b When the on-state drain current fluctuates, the ESL prioritizes checking probe contact and repeating the transfer sweep after repositioning the probe. c In bias temperature instability (BTI) tests, the ESL guides stress-bias selection using device limits and a pre-test, and specifies checks on leakage and measurement range to validate threshold-voltage extraction.

## 3. Details about KAN-based Device Modeling

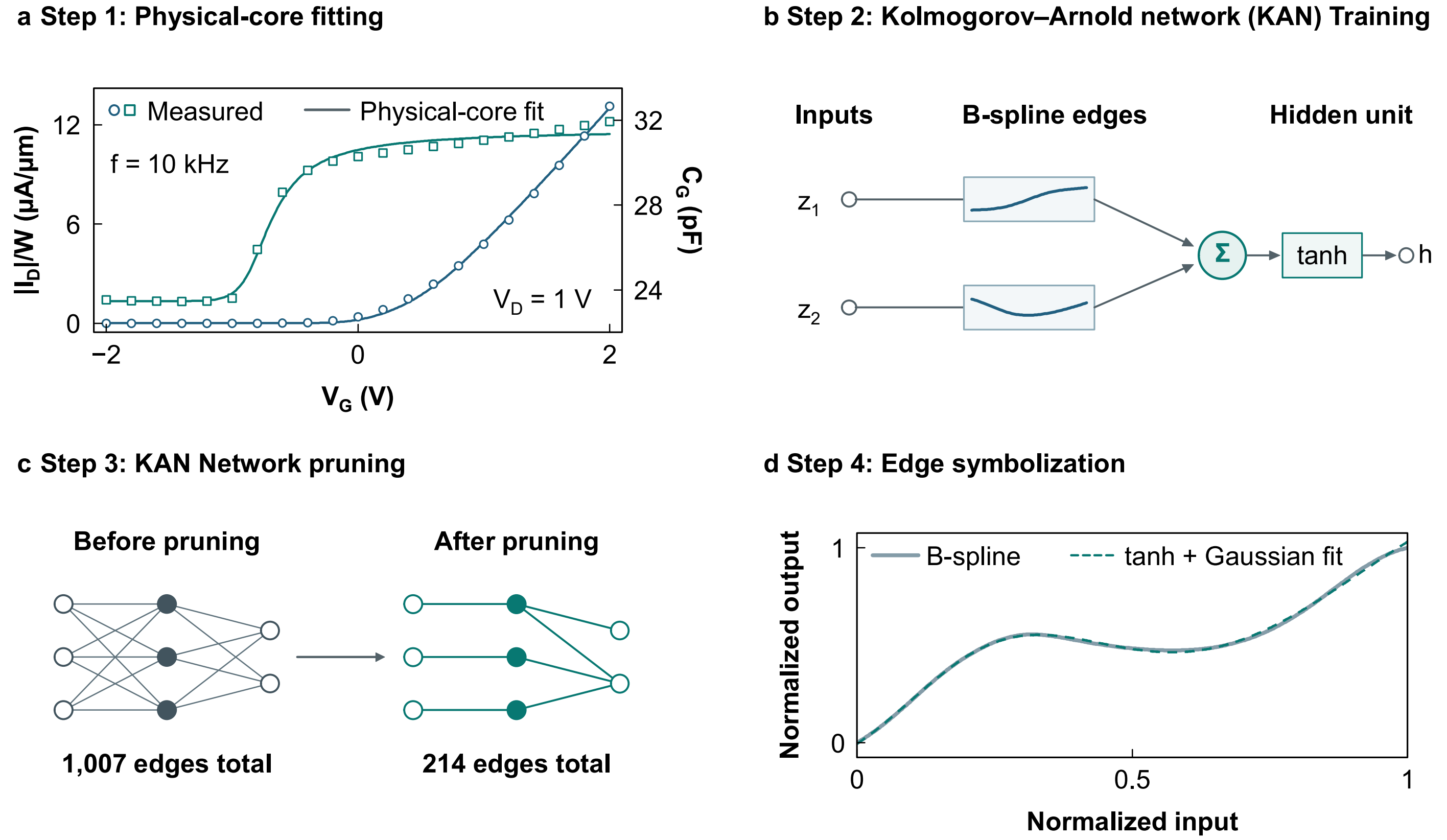

**Supplementary Fig. 3 | Physics-informed Kolmogorov-Arnold network (KAN) modeling of an indium oxide ($InO_x$) transistor.** **a** The charge and transport equations are first fitted to measured I-V and C-V characteristics with all KAN corrections set to zero. Open circles show the width-normalized drain current at $V_D$ = 1 V, open squares show the gate capacitance at 10 kHz, and solid lines show the physical-core fits. **b** The KAN learns how corrections to the baseline parameters, including threshold voltage, current factor and capacitance, vary with gate and drain bias [1][2]. Each edge applies a trainable B-spline to one input, and each hidden unit sums the incoming contributions before applying a tanh activation. **c** Twelve rounds of pruning and retraining reduce the number of active edges from 1,007 to 214. **d** Each retained spline is approximated by one or two elementary functions for export to Verilog-A and circuit simulation in SPICE.

# 4. Details about AC transconductance (AC-$G_m$) Method

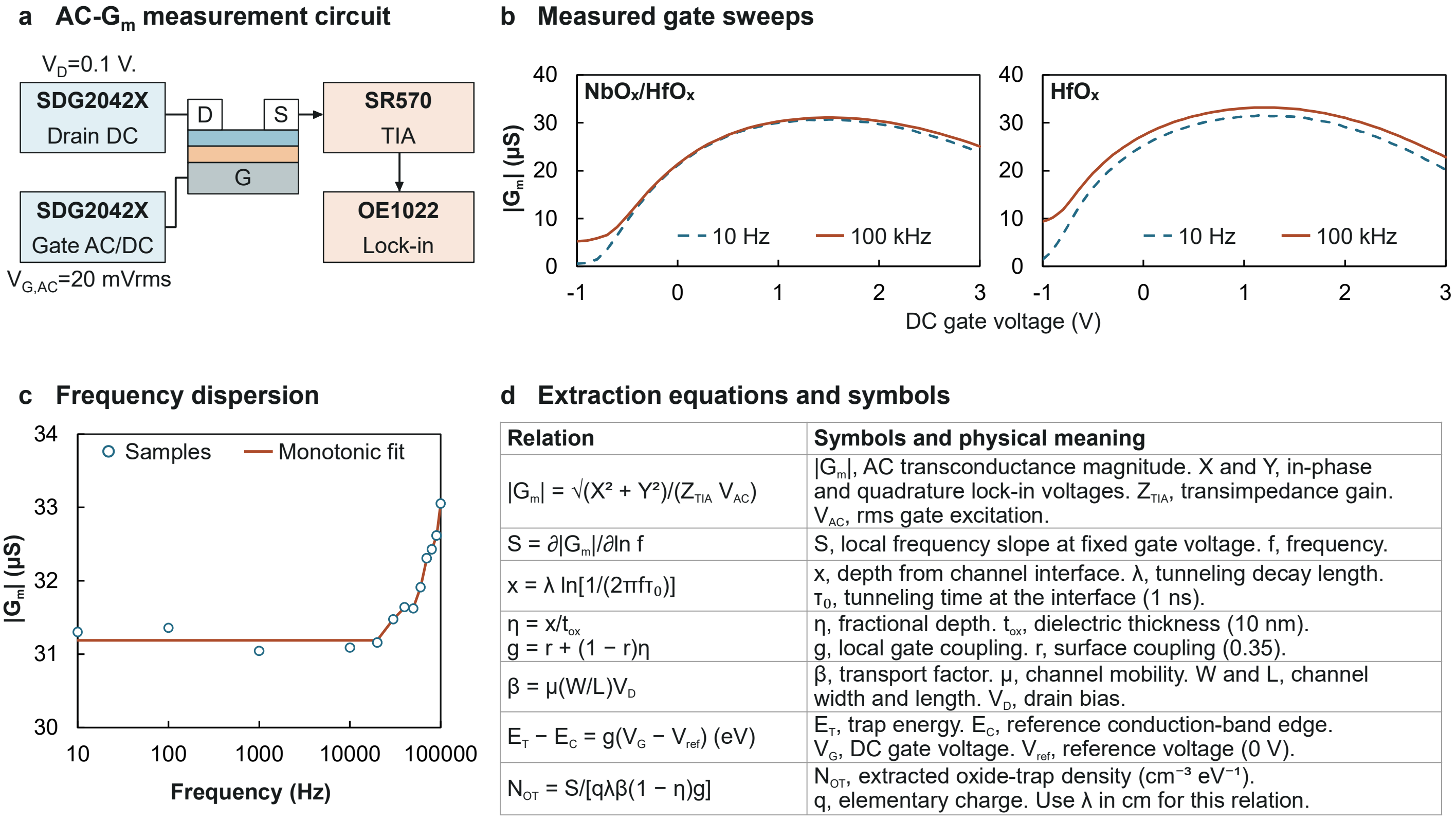

**d Extraction equations and symbols**

| Relation | Symbols and physical meaning |
| --- | --- |
| $\lvert G_m\rvert = \sqrt{(X^2 + Y^2)}/(Z_{TIA}\ V_{AC})$ | $\lvert G_m\rvert$, AC transconductance magnitude. X and Y, in-phase and quadrature lock-in voltages. $Z_{TIA}$, transimpedance gain. $V_{AC}$, rms gate excitation. |
| $S = \partial\lvert G_m\rvert/\partial \ln f$ | S, local frequency slope at fixed gate voltage. f, frequency. |
| $x = \lambda \ln[1/(2\pi f\tau_0)]$ | x, depth from channel interface. $\lambda$, tunneling decay length. $\tau_0$, tunneling time at the interface (1 ns). |
| $\eta = x/t_{ox}$<br>$g = r + (1 - r)\eta$ | $\eta$, fractional depth. $t_{ox}$, dielectric thickness (10 nm).<br>g, local gate coupling. r, surface coupling (0.35). |
| $\beta = \mu(W/L)V_D$ | $\beta$, transport factor. $\mu$, channel mobility. W and L, channel width and length. $V_D$, drain bias. |
| $E_T - E_C = g(V_G - V_{ref})$ (eV) | $E_T$, trap energy. $E_C$, reference conduction-band edge. $V_G$, DC gate voltage. $V_{ref}$, reference voltage (0 V). |
| $N_{OT} = S/[q\lambda\beta(1 - \eta)g]$ | $N_{OT}$, extracted oxide-trap density ($cm^{-3}\ eV^{-1}$).<br>q, elementary charge. Use $\lambda$ in cm for this relation. |

**Supplementary Fig. 4 | Extraction of oxide-trap density by AC-$G_m$ method.** **a** A 20 mVrms sinusoidal excitation is superimposed on the DC gate voltage while the drain is held at 0.1 V. An SR570 transimpedance amplifier converts the AC source current to a voltage, and an OE1022 lock-in amplifier measures its in-phase and quadrature components to determine $G_m$. **b** Gate sweeps at 10 Hz and 100 kHz show weaker frequency dispersion for the $NbO_x/HfO_x$ stack than for $HfO_x$ alone. **c** For the $HfO_x$ device at $V_G$=1.0 V, a nondecreasing fit to the gate-smoothed $G_m$ samples gives the local slope $S= \partial|G_m|/\partial \ln f$. **d** The detailed extraction equation and symbols in AC-$G_m$ [3-5].

# 5. Details about Single-Pulse-Charge-Pumping (SPCP) Method

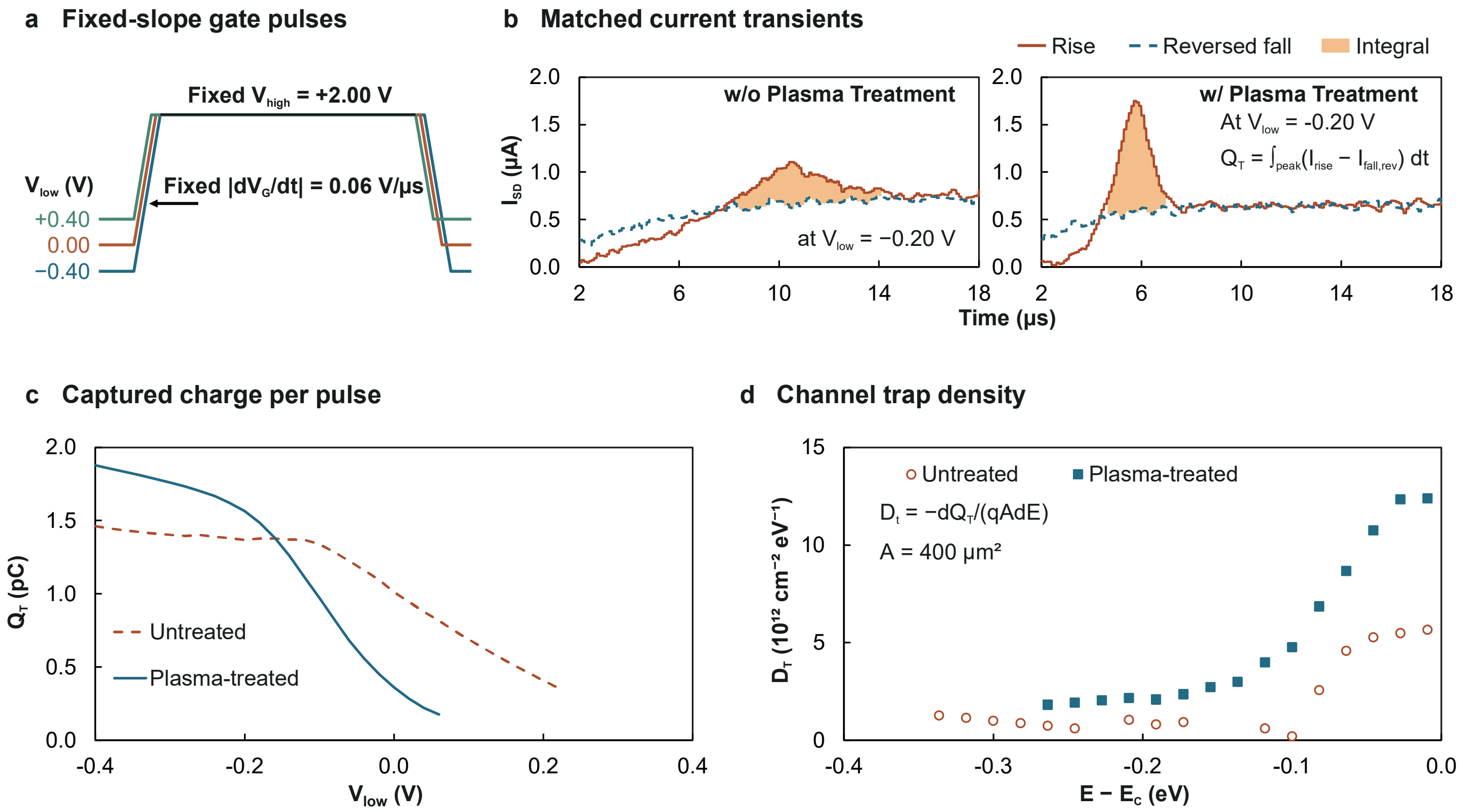

**Supplementary Fig. 5 | Extraction of channel trap density in IGZO transistors by SPCP [6-9]. a** A single gate pulse is applied at each low level ($V_{low}$), with the high level ($V_{high}$) fixed at 2 V and the magnitude of both ramp slopes fixed at 0.06 V/µs. **b** Source-drain current ($I_{SD}$) transients are shown at $V_{low}$ = -0.2 V for untreated and plasma-treated devices. The falling-edge transient is reversed in time and polarity to align the two currents at equal gate voltage. The shaded area between the traces gives the charge captured during the pulse. **c** Repeating this integration at each $V_{low}$ yields the captured charge $Q_T$ as a function of the pulse low level. **d** A surface-potential model converts $V_{low}$ to trap energy relative to the conduction-band edge $E_C$. The channel defect density is calculated as $D_t=-\Delta Q_T/(q \cdot A \cdot \Delta E)$ using the channel area $A=400$ $µm^2$. Near $E_C$, $D_t$ reaches approximately $12.4 \times 10^{12}$ $cm^{-2} \cdot eV^{-1}$ after plasma treatment, compared with $5.6 \times 10^{12}$ $cm^{-2} \cdot eV^{-1}$ in the untreated device.

## 6. $I_D$-$V_G$ Curves of the Used $InO_x$ Transistor

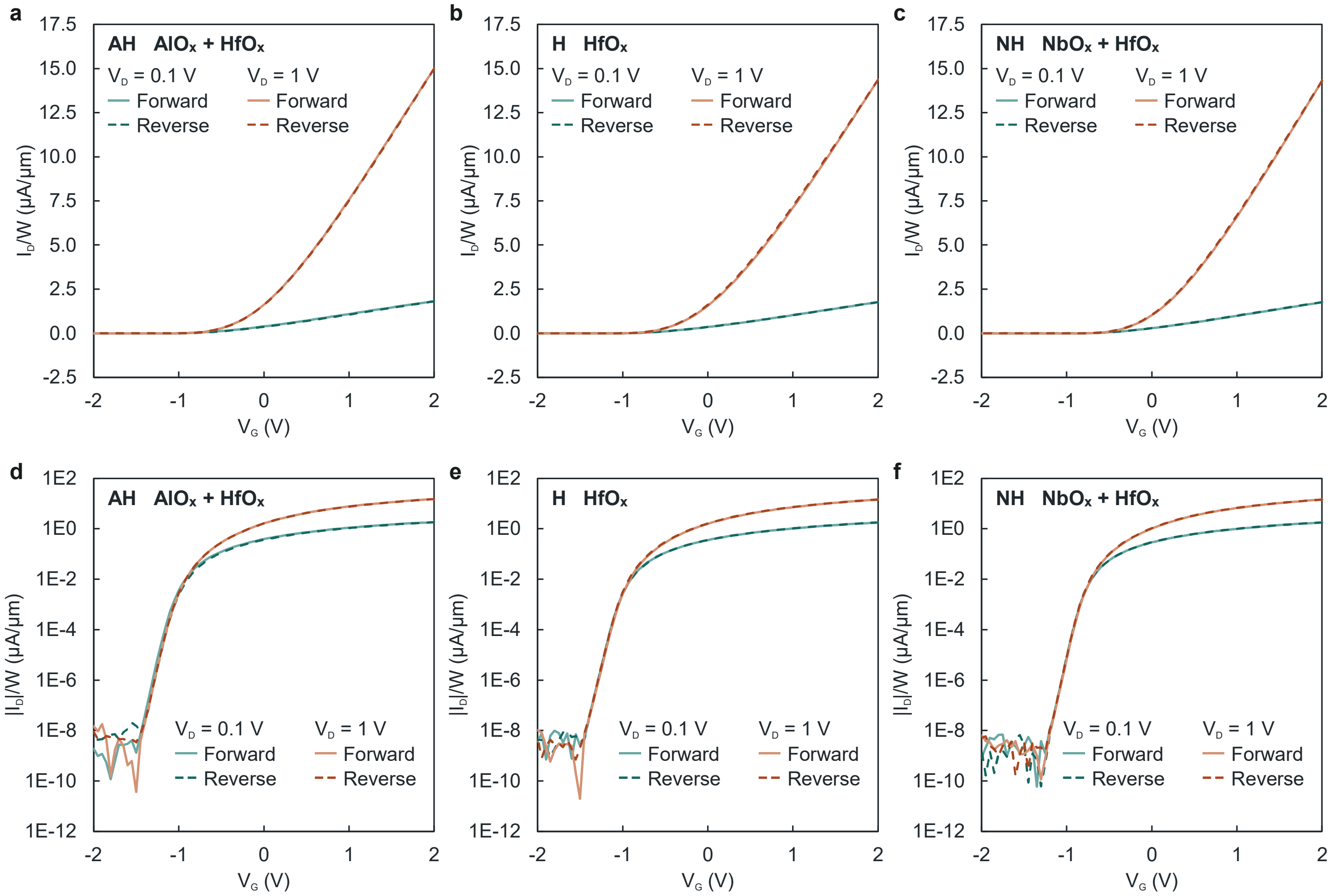

**Supplementary Fig. 6 | Room-temperature transfer characteristics of $InO_x$ transistors with three gate dielectrics.** **a-c** $I_D$-$V_G$ curves for all the $InO_x$ devices, measured at room temperature (RT). **d-f** The corresponding $I_D$-$V_G$ curves on a logarithmic scale. All devices had a channel width of 40 μm and a channel length of 20 μm.

## 7. Modeling Details of MSM Measurement Result

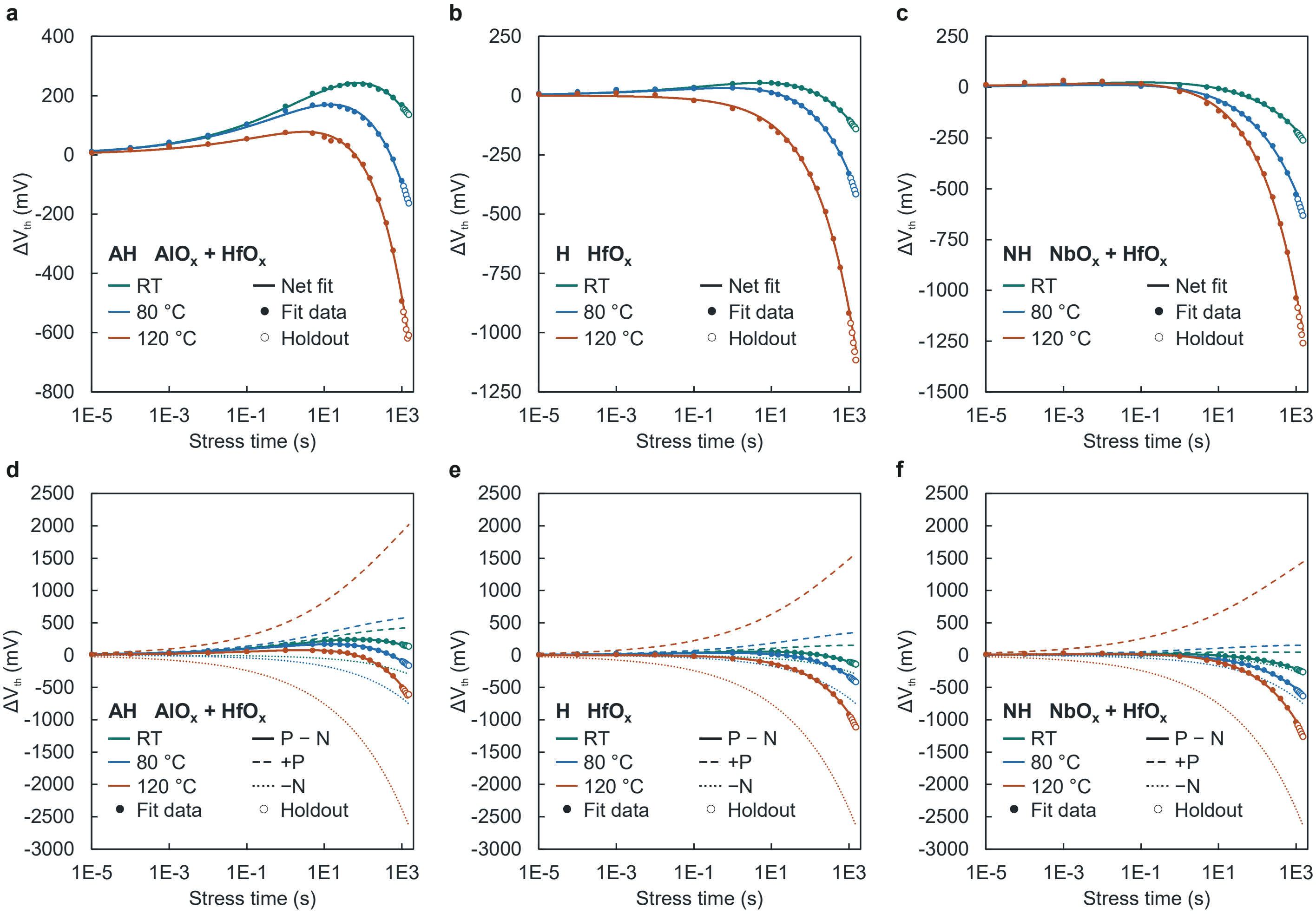

**Supplementary Fig. 7 | Temperature dependence and modeling of threshold-voltage shifts ($\Delta V_{th}$) in $InO_x$ transistors.** **a-c** Measured $\Delta V_{th}$ as a function of stress time for transistors with $AlO_x/HfO_x$, $HfO_x$, and $NbO_x/HfO_x$ gate dielectrics, respectively. Measurements were performed at RT, 80 °C, and 120 °C. Filled symbols indicate data used for fitting (10 μs-1000 s), and open symbols indicate data reserved for validation (1100-1500 s). **d-f** Modeled contributions for the same devices. Dashed lines show the positive stretched-exponential component (+P), dotted lines show the negative power-law component (−N), and solid lines show the net shift (P − N).

## 8. Measurement Data of MSM ($I_D$-$V_G$)

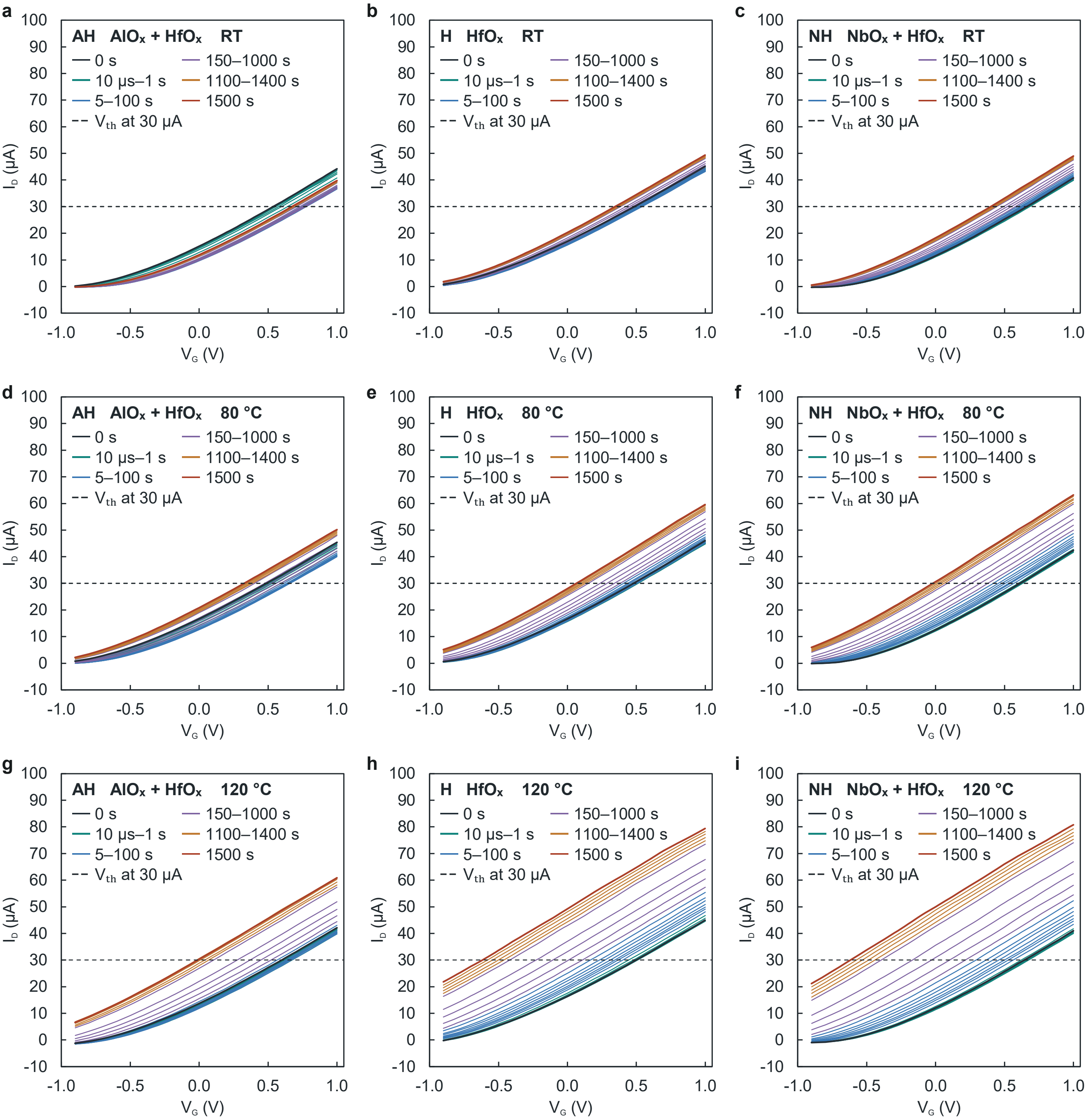

**Supplementary Fig. 8 | Transfer characteristics of $InO_x$ transistors during measure-stress-measure experiments.** The left, middle, and right columns show the AH, H, and NH devices, respectively. **a-c** RT. **d-f** 80 °C.

**g-i** 120 °C. Each panel shows the initial transfer curve (0 s) and subsequent curves measured after cumulative stress times from 10 µs to 1500 s. During stress, the $V_G$ and $V_D$ were +3 V and 0 V, respectively. Transfer curves were recorded at a drain voltage of 0.1 V. The horizontal dashed line marks the drain current of 30 µA used to extract the threshold voltage from each sweep.